\documentclass[11pt,a4paper]{article}
\usepackage[T1]{fontenc}
\usepackage[utf8]{inputenc}
\usepackage{lmodern,microtype,amsmath,amssymb,booktabs,graphicx,float,xcolor}
\usepackage[margin=23mm]{geometry}
\usepackage[font=small,labelfont=bf]{caption}
\usepackage{tabularx,enumitem}
\usepackage{parskip,tikz}
\usepackage{csquotes}
\setlist{itemsep=2pt,topsep=4pt}
\usepackage[hidelinks]{hyperref}
\newcommand{\Rey}{\mathrm{Re}}
\newcolumntype{Y}{>{\raggedright\arraybackslash}X}
\title{Detecting a~scalar source in turbulent flow over an open cavity:\\ where and when should we measure?}
\author{Olga~Majlingová\\\small Department of Technical Mathematics, CTU in Prague\\\small\href{mailto:olga.majlingova@fs.cvut.cz}{olga.majlingova@fs.cvut.cz}}
\date{ }
\begin{document}
\maketitle
\begin{center}\begin{minipage}{.9\linewidth}\small
\centerline{\bf Abstract}
Can downstream concentration measurements reveal a~hidden scalar source in turbulent flow over an open cavity? 
We train neural networks on large-eddy simulations to detect and locate a~source 
when inlet conditions are known but the instantaneous velocity field is unknown.\linebreak
From the outlet window alone, the networks detect most channel sources but few deep cavity sources. 
Detectability depends on measurement error and knowledge of the background.
With simulated random and calibration errors, one cavity probe raises balanced accuracy from 0.784 to 0.871 on 640 validation runs. 
With eight probes, the first 20 snapshots give higher balanced accuracy than the last 20, but the full record improves detection of deep sources. 
In a~separate, preplanned test on 444 runs in 64 unseen flows, 
balanced accuracy at a~common threshold was 0.774 for the window alone, 
0.913 with eight probes at mid-depth and 0.936 with two rows of four. 
The difference between the two layouts was inconclusive (0.023, 95\,\% interval $-0.002$ to 0.051). 
The depth-specific estimates suggest a~trade-off. 
With two rows, sensitivity rose from 66 to 94\,\% near the cavity mouth and fell from 94 to 90\,\% below mid-depth.
In a~separate threshold-transfer experiment with new turbulence realizations and familiar inlets, 
two rows detected 96\,\% of sources compared with 85\,\% for the mid-depth row at layout-specific thresholds 
chosen on validation to limit false alarms to 5\,\%. 
Each layout gave one false alarm in 64 source-free runs. 
\\
All results concern an initially scalar-free domain.
\end{minipage}\end{center}

\section{Introduction}
A~turbulent channel flow passes over an open cavity and carries a~passive scalar. 
Somewhere in the channel or in the cavity there may be a~hidden source of the same scalar. 
We measure the concentration in a~downstream window and, in some experiments, 
at points inside the cavity and ask whether the source exists and where it lies.

In a~companion article~\cite{article} we predicted the concentration from known inputs, including the source. 
Here we go in the opposite direction, from the concentration to the source, 
on the same published simulations~\cite{dataset}. 
The dataset poses this inverse problem with a~single observation: 
a~window near the channel outlet. We first asked
\begin{itemize}
\item[(Q1)] \emph{Can the source be detected from the outlet window alone?}
\end{itemize}
Our models found most channel sources but few deep cavity sources. To investigate why, we compare paired simulations with identical velocity fields. We then ask how much the observations can be improved at a~given probe budget.
\begin{itemize}
\item[(Q2)] \emph{How do probe count and placement affect source detection?}
\item[(Q3)] \emph{How much can we learn from the first or the last third of the record?}
\end{itemize}
We retrain the network for each observation design on the same simulated flows. 
We first compare three layouts with eight probes each. 
In a~subsequent timing experiment we hold the layout and the number of readings fixed and vary the observation interval. 
Two further checks address whether the ordering of the layouts persists when we exclude direct sampling of the source region 
and when we replace the neural network with classifiers using summary features.

\paragraph{Related work.} 
Estimating a~source from remote concentration measurements is an established inverse problem in atmospheric dispersion~\cite{hutchinson2017}. 
Keats et al.~\cite{keats2007} used Bayesian inference to quantify uncertainty about a~source in an urban environment. 
In turbulent channel flow, adjoint methods have been used to reconstruct source intensity from downstream measurements~\cite{cerizza2016} 
and the spatial distribution of steady sources~\cite{wang2019}. 
Mons et al.~\cite{mons2019} studied how sensor placement affects source reconstruction by ensemble variational data~assimilation. 
In these channel studies, flow simulations enter the reconstruction procedure. 
We use simulations to train a~network that estimates source probabilities from a~new record without solving the flow equations again. 
This approach belongs to the family of simulation-based inference methods that learn conditional distributions from simulated examples~\cite{cranmer2020,papamakarios2016}.

The choice of sensors depends on the objective. 
Sparse sensors can be selected to reconstruct a~field~\cite{manohar2018}, 
whereas contamination monitoring may prioritize response time and sensitivity in buildings~\cite{liu2009} or detection probability in water networks~\cite{cardoso2021}. 
In turbulent plumes, a~fixed sensor may encounter intermittent bursts of scalar~\cite{celani2014}. 
Rigolli et al.~\cite{rigolli2022} compared the predictive value of timing and intensity features for locating an odour source. 
Piro et al.~\cite{piro2025} combined predictions from several models to localize a~source using static sensors. 
Closely related work by Kim, Oh and Choi~\cite{kim2026} addresses machine-learning prediction of source location 
from remote sensors in turbulent channel flow.

We study detection and localization together. 
A~source may be absent, and scalar entering through the inlet can obscure the signal of an internal release. 
Source-free runs allow us to measure false alarms. 
By varying the probe layout and observation interval in an initially clean domain, 
we ask which sources become easier to detect 
and which remain difficult to distinguish from the inlet background.

\section{The inverse problem}
\subsection{Known and unknown quantities}
The large-eddy simulations are three-dimensional, with periodic spanwise boundaries. We observe one plane. 
The Reynolds and molecular Schmidt numbers are $\Rey=U_bH/\nu$ and $Sc=\nu/D=0.08$, 
where $\nu$ is the kinematic viscosity and $D$ the molecular diffusivity. 
The flow is spun up for two flow-through times before the scalar is released~\cite{dataset}. 
The stored plane has $400\times200$ cells. 
The channel occupies the rows $y=101$ to 198; the cavity below it the columns $x=101$ to 299 and rows $y=1$ to 100. 
The flow runs from left to right. 
When a~source is present, its center lies on the stored plane. 
At each scalar time step after spin-up, the simulator checks the three-dimensional distance $d$ from this fixed center. 
For a~spherical source of radius $r$ (3 to 8 cells), the source update is
\[
 C\leftarrow\max\{C,\tfrac12[1-\tanh((d-r)/0.8)]\}
 \qquad (d\le r+2.5).
\]
Outside this range the source contributes no direct update. A~stronger incoming plume is left unchanged. 
This update imposes a~local lower bound on concentration. 
The amount of scalar added at each update depends on the concentration already present, 
so the release rate can vary with the flow. 
Concentrations and additive errors are in units of the nominal source concentration.
\begin{figure}[ht]\centering
\begin{tikzpicture}[x=.03cm,y=.03cm,font=\small]
\fill[blue!5] (0,100) rectangle (400,198) (101,0) rectangle (299,100);
\fill[blue!22] (350,100) rectangle (400,198);
\draw[thick] (0,198)--(400,198)--(400,100)--(299,100)--(299,0)--(101,0)--(101,100)--(0,100)--cycle;
\draw[dashed] (101,100)--(299,100);
\draw[->,thick] (10,149)--(80,149) node[midway,above]{Inlet};
\node at (200,150){Channel};
\node at (375,150){$W$};
\foreach \x in {125,175,225,275} \foreach \y in {40,90} \fill[orange!80!black] (\x,\y) circle[radius=2.3pt];
\fill (165,65) circle[radius=4pt] node[right=5pt]{Source};
\node at (200,18){Cavity};
\draw[->] (15,15)--(60,15) node[right]{$x$};
\draw[->] (15,15)--(15,60) node[above]{$y$};
\end{tikzpicture}
\caption{Observation plane with the outlet window $W$, the $4+4$ probes (orange) and an example source (black).}
\end{figure}
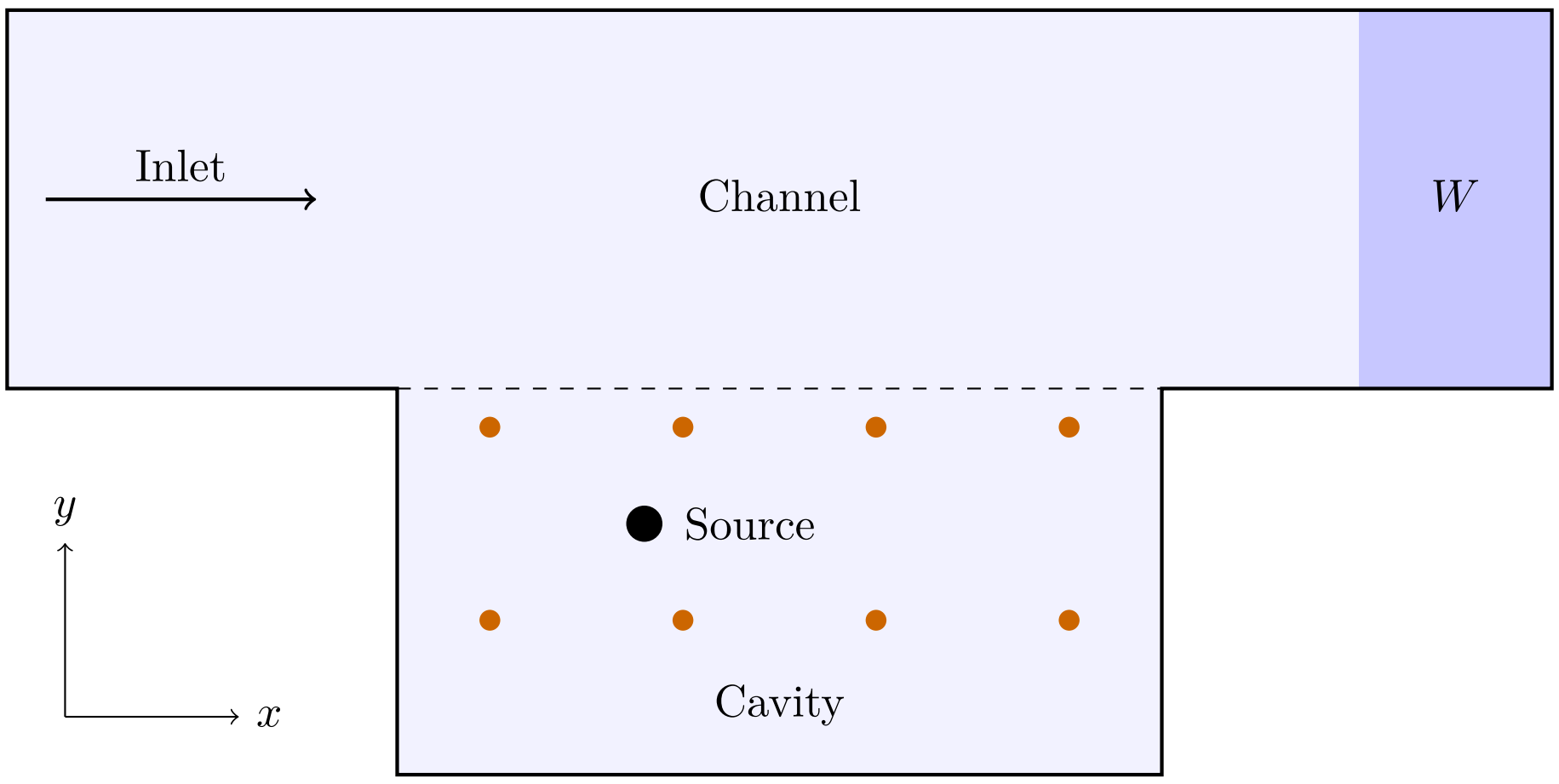

The scalar concentration is initially zero and is observed at 60 snapshots $K=0,\dots,59$ over three flow-throughs. 
Consecutive snapshots are $20/98\approx0.2$ apart in units of $H/U_b$, 
where $H$ is the channel height and $U_b$ the bulk velocity. 
\emph{Given} are the measured concentrations, the inlet profiles of concentration and velocity, and $U_b$. 
\emph{Hidden} are the instantaneous velocity and the concentration everywhere else.

\subsection{Observations}
\begin{itemize}
\item \textbf{Window} $W$: the concentration at $x=350$ to 399, $y=101$ to 198, at all snapshots.
\item \textbf{Probes}: the concentration at $n$ points $(x_k,y_k)$ inside the cavity, at all snapshots. 
A~\emph{layout} is the set of these points.
\end{itemize}
Each layout adds $60n$ readings to the 294,000 window readings. 
Probes sample stored fields without disturbing the flow. 
The window-only baseline retains the known inlet profiles and bulk velocity. 
Source positions are not excluded from the window or the vicinity of a~probe. 
A~reading can therefore sample the source region directly. 
We examine this possibility on validation and the twins in Section~\ref{sec:overlap}.

\paragraph{Sensor error.} 
To examine sensitivity to small signals we compare noise-free readings with simulated measurements
\[
 C' = (1+k)\,C+\varepsilon,\qquad \varepsilon\sim\mathcal N(0,\,0.01^2),\qquad k\sim\mathcal N(0,\,0.02^2),
\]
with $\varepsilon$ independent for every point and snapshot, 
and one calibration error $k$ per run for the window and for each probe. 
Drift and delayed response are not modeled.

\subsection{Posterior distribution of the source}
The hypothesis $h=0$ means \enquote{no source}; $h=1,\dots,3750$ places the center of the source 
in one of the $4\times4$-cell blocks of the fluid. Given the observations and known inputs $o$, the network estimates the conditional distribution $p(h\mid o)$, which we call the posterior. Target smoothing, augmentation and finite training data~can make it differ from the exact posterior under the simulation design. The probability of a~source is $p_{\rm src}=1-p(0\mid o)$. We report a~source when
$p_{\rm src}$ exceeds the training fraction of source-bearing runs, $\pi_{\rm src}=3810/5052\simeq0.754157$, unless we explicitly select a~threshold to limit false alarms. For the true posterior under the training distribution, thresholding at $\pi_{\rm src}$ maximizes
the expected balanced accuracy, the mean of the share of sources detected and the share of source-free runs recognized. 
The estimated position is the block center that minimizes the expected Euclidean distance to the possible centers, 
weighted by their probabilities conditional on source presence. 
We measure the error from this estimate to the actual source center in grid cells, including missed sources. 
The reported 90\,\% radius is the smallest radius around the estimate enclosing at least 90\,\% of the conditional mass on block centers.

Two proper scores~\cite{gneiting2007} assess the probabilities without a~decision threshold. 
The Brier score is the mean of $(p_{\rm src}-y)^2$ with $y=1$ for source-bearing runs and $y=0$ otherwise. 
The logarithmic score is the mean of $-\log_2p(h\mid o)$ at the true hypothesis. 
For both, lower is better. 
We express the improvement in logarithmic score over a~reference distribution $q$ as a~gain in bits per run,
\[
 G=\frac{1}{N}\sum_{i=1}^{N}\log_2\frac{p(h_i\mid o_i)}{q(h_i)}.
\]
For validation, the twins and the new hidden test, $q(0)=1242/5052$. 
The remaining mass is distributed in proportion to the training counts of the source blocks plus 0.5 per block. 
When two layouts use the same reference on the same runs, their gain difference equals the reduction in logarithmic score.

\section{Data~and method}
\subsection{Runs}
We use the training and validation parts of the published dataset~\cite{dataset}: 
5,052 scalar runs in 739 flows for training and 640 runs in 92 other flows for validation. 
The Reynolds number is approximately 2750 to 7340. 
Of the validation runs 171 have no source, 275 a~source in the channel and 194 one in the cavity.

The core simulations use a~scrambled Sobol sequence, with eight scalar runs per flow before exclusions~\cite{dataset}. 
The design assigns 25\,\% of runs to no source, 45\,\% to a~channel source and 30\,\% to a~cavity source. 
The generator maps a~uniform Sobol coordinate to a~radius $r_0$ between 3 and 8 cells and sets $m=\lceil r_0\rceil+2$. 
Conditional on region and radius, it maps two further coordinates uniformly to the following rectangles:
\[
\begin{aligned}
\text{channel:}\quad &110\le x\le390, &101+m\le y\le198-m,\\
\text{cavity:}\quad &101+m\le x\le299-m, &1+m\le y\le97.
\end{aligned}
\]
The coordinates and radius are then rounded to two decimal places. 
The realized counts depend on the flow split and the exclusion of the sinusoidal scalar inlet family from training and validation.

A~second check uses the \texttt{twin2} experiment (hereafter the twins) of the same dataset: 
32 inlets taken from training flows, each with two new realizations of the turbulence. 
In every realization one source-free run and seven runs with a~source share exactly the same velocity, 512 runs in total. 
The sources lie at 24 fixed positions and have radius 5.5 cells. 
Within a~realization the runs share the scalar inlet profile as well as the velocity field. 
Each position occurs for 9 or 10 inlets, with two realizations per inlet. 
The twins played no part in training or in stopping it, but their inlets are known to the network.

Earlier experiments on the hidden set \texttt{eval\_source} (438 runs in 64 flows) 
included window-only models (Section~\ref{sec:window}) and a~preliminary model with eight probes. 
We treat these results as exploratory. 
The subsequent systematic comparison of seven layouts uses validation and twins only. 
The window and two of the layouts were then tested once on a~new hidden set (Section~\ref{sec:hidden}),
 which is not part of the published dataset.

\subsection{Network}
The 60 window snapshots enter as channels of a~convolutional network, together with the two inlet profiles. 
The probe series and $U_b$ enter the network through two projections, 
one added to the encoder output and the other to the final hidden representation (Appendix~\ref{app:network}). 
The window-only model uses just the first projection for $U_b$. 
The classification head returns logits for all 3751 hypotheses. 
The network has about 31 million parameters. We train it with AdamW for 6,000 steps with batch size 32. 
The loss combines cross-entropy for the source hypotheses, with Gaussian smoothing of the position target over neighbouring blocks, 
and an auxiliary Gaussian negative log-likelihood for the source radius. 
We evaluate only presence and position. 
Every 500 updates we evaluate an exponential moving average of the weights and retain the checkpoint with the lowest validation logarithmic score. 
For each layout the prediction is the average posterior of five networks with different seeds. 
For a~fixed velocity field without a~source, scalar transport is linear in the inlet concentration. 
We augment training by mixing pairs of source-free records from the same flow and mixing their inlet profiles with the same weights.

\paragraph{Input representation.} 
In the noisy experiments each snapshot contributes two channels. 
The linear feature is $2C'-1$ clipped to $[-1.2,1.2]$ and the second feature is $\operatorname{arsinh}(C'/0.01)/\operatorname{arsinh}(100)$. 
The latter is approximately linear near zero and grows logarithmically in magnitude for large inputs. 
During training we resample the measurement errors for each example. 
The main validation and twin comparisons use one fixed noise realization per run.

\paragraph{Controlled retraining.} In the precision, timing and density experiments we use five matched seeds (0--4). For the noise-free precision experiment we clip $C$ to $[0,1]$, obtaining $\widetilde C$. The first feature is $2\widetilde C-1$. The second is either zero or
\[
 L(C)=1-2\,\frac{\log_{10}(\max\{\widetilde C,10^{-7}\})}{\log_{10}(10^{-7})}.
\]
In the timing experiment we mask both features after transformation. 
We use AdamW with weight decay 0.05, a~base learning rate of $3\times10^{-4}$ with a~300-step linear warm-up factor and cosine decay, 
and a~gradient norm limit of 1. 
The batches and window noise are paired across variants within each experiment. 
Initial weights are matched only for networks of the same input dimensions.

\paragraph{Uncertainty.} 
Reported intervals are pointwise 95\,\% percentile intervals 
from 10,000 bootstrap samples of whole flows (validation) or inlets (twins). 
All layouts share the same samples, so differences are paired. 
For threshold transfer we re-estimate the thresholds in each validation resample and apply them to the corresponding resample of twin inlets.
For the new hidden set we drew 1,000 paired bootstrap samples of 64 flows with replacement, retaining all eligible runs of each sampled flow. 
We report pointwise 95\,\% percentile intervals. 
A~sensitivity check with 10,000 resamples gave an interval of [$-0.003$, 0.051] for the primary difference in balanced accuracy.
The intervals do not account for model selection, multiple comparisons or variation across training seeds. 
Where reported, the range over the five individual networks describes the last source of variation. 
For the Sobol designs, the intervals describe sensitivity to resampling the observed flow groups. 
Their nominal coverage under repeated randomizations of the Sobol sequence has not been established.

\section{The outlet window alone}
\label{sec:window}
\subsection{What the window reveals}
Table~\ref{tab:window} gives the noise-free results. 
With the logarithmic feature, the network detects at least 95\,\% of channel sources in both streamwise bands. 
In the cavity it detects 67\,\% of sources at $y\ge85$ but only 3\,\% at $y<50$.

\begin{table}[H]\centering\small
\begin{tabularx}{\linewidth}{@{}Yccc@{}}\toprule
Exploratory set, 438 runs, no noise & input $2C-1$ & with $\log_{10}C$ & with $\log_{10}C$, $C<0.01\to0$\\\midrule
balanced accuracy & 0.776 & 0.834 & 0.782\\
false alarms (112 runs) & 2.7\,\% & 0\,\% & 1.8\,\%\\
detected: channel, $x<200$ (65) & 80\,\% & 95\,\% & 82\,\%\\
detected: channel, $x\ge200$ (133) & 99\,\% & 99\,\% & 99\,\%\\
detected: cavity, $y\ge85$ (15) & 7\,\% & 67\,\% & 7\,\%\\
detected: cavity, $70\le y<85$ (31) & 0\,\% & 35\,\% & 0\,\%\\
detected: cavity, $50\le y<70$ (22) & 14\,\% & 5\,\% & 14\,\%\\
detected: cavity, $y<50$ (60) & 2\,\% & 3\,\% & 2\,\%\\\bottomrule
\end{tabularx}
\caption{The window alone on \texttt{eval\_source}. 
In parentheses the number of runs. 
We evaluated the model with the linear input alone before developing the two logarithmic variants on the training and validation data.}
\label{tab:window}
\end{table}

\paragraph{Sensitivity to small concentrations.} 
A~source can deliver scalar to the window before the inlet plume arrives.
For cavity sources at $y\ge85$, adding the logarithmic feature increased detection from 7 to 67\,\% in 15 runs.
In the detection-limit variant, we set concentrations below 0.01 to zero in both features 
and replaced the logarithmic floor and normalization constant $10^{-7}$ in $L(C)$ by 0.01. 
Detection fell to 7\,\% again. 
This comparison changes both the detection limit and the scaling of the logarithmic feature.

Two effects may contribute to the benefit of the logarithmic feature. With the original input representation, $2C-1$ rounds to $-1$ for all positive $C$ up to about $0.001$, which affects 16\,\% of the positive window values on the validation set. 
The logarithm also changes the relative weight of small signals during training. 
To separate them we trained four new variants without noise, 
with five paired seeds each 
and identical 32-bit arithmetic after the input (Table~\ref{tab:precision}). 
The original path stores concentrations in FP16 and rounds the assembled inputs, 
including the inlet profiles and bulk velocity, to BF16. 
The comparison path uses FP32 throughout. 
Even in FP32, $2C-1$ rounds to $-1$ for sufficiently small $C$ (up to about $1.49\times10^{-8}$), affecting 10.2\,\% of positive validation values.

\begin{table}[H]\centering\small
\begin{tabularx}{\linewidth}{@{}Ycccc@{}}\toprule
 & \multicolumn{2}{c}{input $2C-1$} & \multicolumn{2}{c}{with $\log_{10}C$}\\\cmidrule(lr){2-3}\cmidrule(l){4-5}
Input path & original & FP32 & original & FP32\\\midrule
balanced accuracy, validation & 0.743 & 0.745 & 0.824 & 0.821\\
balanced accuracy, twins & 0.717 & 0.717 & 0.790 & 0.790\\
detected at $y\ge85$, validation / twins & 15 / 12\,\% & 15 / 12\,\% & 85 / 71\,\% & 85 / 71\,\%\\
detected at $y<50$, validation / twins & 4 / 0\,\% & 0 / 0\,\% & 3 / 0\,\% & 3 / 0\,\%\\\bottomrule
\end{tabularx}
\caption{Input precision and input transformation for the window alone, without noise. 
Newly trained networks.}
\label{tab:precision}
\end{table}

Increasing the input precision produced little change in overall detection performance. 
Specifically, 
on the validation set 32-bit input changes the balanced accuracy by 0.001 [$-0.014$, 0.022] without the logarithm 
and by $-0.003$ [$-0.010$, 0.000] with it. 
The logarithm raises it by 0.077 [0.053, 0.107] even in 32-bit precision. 
The benefit of the logarithmic feature thus persists when we remove the FP16 storage and BF16 input conversions.

\subsection{Are deep cavity sources detectable in principle?}
For each paired comparison on the twins let $m_0$ and $m_1$ be the noise-free window records for the same flow without and with a~specified source.
An ideal observer knows both records, including the background and the difference $d=m_1-m_0$. This is a~test of two simple hypotheses without a~search over positions.
For an independent Gaussian error of standard deviation $\sigma$, 
the most powerful test at a~false-alarm rate of 5\,\% detects the source with probability $\Phi(\lVert d\rVert_2/\sigma-1.645)$. 
In a~separate worst-case analysis, for an additive error of arbitrary shape bounded by $\pm e$, 
the two cases can produce identical records exactly when $\|d\|_\infty\le2e$. 
This overlap precludes guaranteed separation. 
It gives no probability of error and differs from the multiplicative calibration model used for the layouts.
\begin{itemize}
\item \textbf{Random error, $\sigma=0.01$:} 
the mean detection probability at each cavity position ranges from 90 to 100\,\%, except at $(130,20)$, where it is 66\,\%. 
\item \textbf{Bounded additive error, $e=0.02$:} 
at $y\le50$ the sets of possible records overlap in 85 to 100\,\% of the runs. 
For $e=0.005$ and $y\le50$, the overlap occurs in every pair at $x=130$ and in 20 to 50\,\% of pairs at the other two streamwise positions.
\end{itemize}
As an exploratory benchmark with independent noise of standard deviation 0.01, we also consider an unknown background. 
For a~full window record $o$, the linear score is $w^\top(o-\mu)/\|w\|_2$, with $w=(S+\sigma^2I)^{-1}d^*$ 
and background mean $\mu$ estimated from the same controls as $S$. 
The covariance $S$ of the source-free records comes from the 1,413 source-free training and validation runs, 
without those that share the flow conditions of the tested inlet. 
The trace $d^*$ is the mean of $d$ for the same source position over the other inlets.
At $y\le50$ this observer separates runs with and without a~source with an area~under the ROC curve (AUC) of 0.50 to 0.52, where 0.5 is chance. 
Even with the exact trace $d^*=d$, which no real detector has, the AUC is only 0.51 to 0.56. 
For each position we compute the AUC across all source and control records, then average over 30 noise realizations. 
The exact trace is specific to each pair, so the resulting scores use different filters across pairs. 
This exploratory AUC provides no upper bound on detection performance.

The ideal observer can accumulate evidence across 294,000 synchronized readings with independent errors. 
Temporal or spatial correlations would change the covariance of these errors and could reduce the advantage of pooling weak signals.

The answer to Q1 is therefore incomplete:\\ 
our networks detect few deep sources from the window, and the observer calculations leave open whether other methods could do better.

\section{Adding probes in the cavity}
\label{sec:probes}
\subsection{What the probes see}
For a~source at $y<50$ the largest concentration on a~row of eight probes at $y=50$ reaches a~median of 0.07 by snapshot $K=8$. 
In source-free runs the median time at which any of them reaches 0.01 is $K=22$. 
These summaries suggest an early signal above the simulated noise level. 
Section~\ref{sec:timing} tests which part of the record the networks need.

\subsection{Eight probes at mid-depth}
Table~\ref{tab:k8} compares the window with and without eight probes at $y=50$, $x=115,140,\dots,290$.

\begin{table}[H]\centering\small
\begin{tabularx}{\linewidth}{@{}Ycccc@{}}\toprule
 & \multicolumn{2}{c}{no noise} & \multicolumn{2}{c}{with sensor error}\\\cmidrule(lr){2-3}\cmidrule(l){4-5}
 & window & + 8 probes & window & + 8 probes\\\midrule
balanced accuracy, validation & 0.821 & 0.982 & 0.784 & 0.923\\
balanced accuracy, twins & 0.788 & 0.980 & 0.724 & 0.919\\
false alarms, validation / twins & 1.2 / 1.6\,\% & 0 / 0\,\% & 0.6 / 3.1\,\% & 5.3 / 1.6\,\%\\
median position error in the cavity [cells] & 47 & 7.7 & 50 & 12\\\bottomrule
\end{tabularx}
\caption{Effect of eight probes at mid-depth. Position errors are from the validation set.}\label{tab:k8}
\end{table}

With the sensor error, 
the probes raise the balanced accuracy by 0.139 [0.106, 0.169] on the validation set and by 0.194 [0.138, 0.251] on the twins.
At $y<50$ the network finds 95\,\% of the validation sources instead of 1\,\%. 
One region remains difficult: just below the mouth near the upstream wall, at $x=130$, $y=95$, it finds one of 20 twin sources.

\subsection{How many probes, and where?}
\label{sec:layouts}
\begin{figure}[H]\centering
\includegraphics[width=\linewidth]{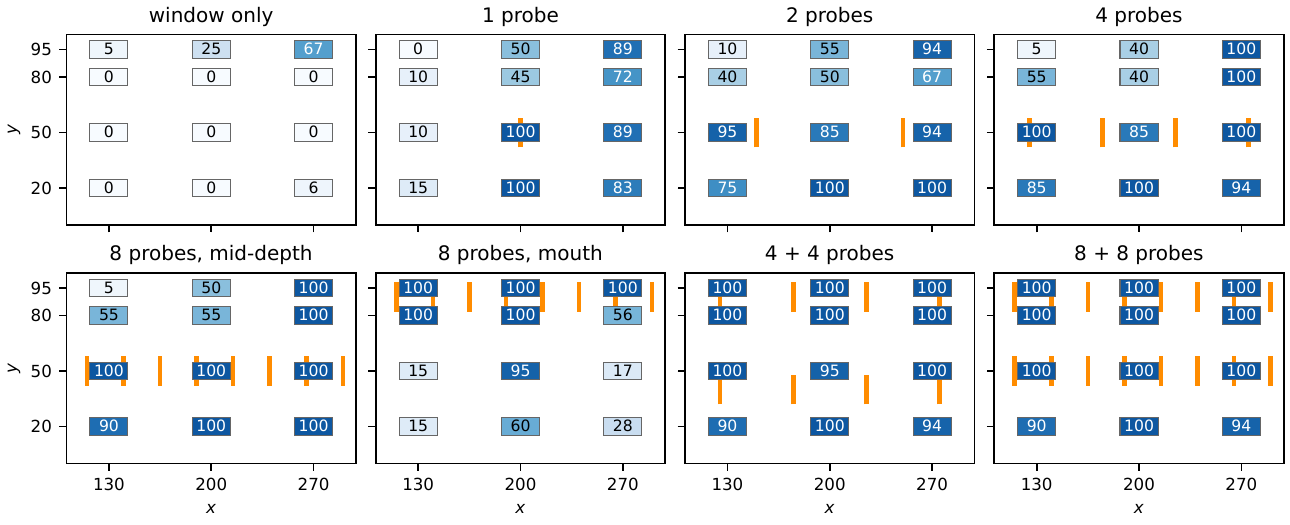}
\caption{The cavity with the probe layouts (orange bars, centred at the probe) and the percentage of twin sources detected at each of the 12 cavity
positions, with sensor error. All layouts include the outlet window, which lies outside the picture. Each position has 18 to 20 runs.}
\label{fig:layouts}
\end{figure}

We compare seven layouts, all with the window and the same sensor error (Fig.~\ref{fig:layouts}, Table~\ref{tab:layouts}). 
They were fixed before training: rows of one, two, four and eight probes at mid-depth ($y=50$); 
eight probes just below the mouth ($y=90$); two rows of four at $y=90$ and $y=40$; and two rows of eight at $y=90$ and $y=50$.
The streamwise coordinates are $200$ for one probe, $150,250$ for two, $125,175,225,275$ for four and $115,140,\ldots,290$ for eight per row. 
Both rows use the same streamwise coordinates.

\begin{table}[H]\centering\small
\begin{tabularx}{\linewidth}{@{}Yccccccc@{}}\toprule
 & \multicolumn{2}{c}{balanced accuracy} & false & position & \multicolumn{3}{c}{cavity sources detected}\\\cmidrule(lr){2-3}\cmidrule(l){6-8}
Cavity probes & validation (range) & twins & alarms & error & $y\ge70$ & $50\le y<70$ & $y<50$\\\midrule
none & 0.784 & 0.724 & 0.6\,\% & 50 & 17\,\% & 0\,\% & 1\,\%\\
1, mid-depth & 0.871 (0.862--0.872) & 0.846 & 3.5\,\% & 30 & 48\,\% & 54\,\% & 60\,\%\\
2, mid-depth & 0.901 (0.891--0.908) & 0.885 & 5.8\,\% & 25 & 61\,\% & 74\,\% & 86\,\%\\
4, mid-depth & 0.920 (0.907--0.914) & 0.892 & 4.1\,\% & 16 & 56\,\% & 92\,\% & 91\,\%\\
8, mid-depth & 0.923 (0.915--0.927) & 0.919 & 5.3\,\% & 12 & 66\,\% & 92\,\% & 95\,\%\\
8, mouth & 0.876 (0.869--0.886) & 0.871 & 3.5\,\% & 17 & 100\,\% & 44\,\% & 34\,\%\\
\textbf{4 + 4, two rows} & \textbf{0.942} (0.940--0.956) & \textbf{0.967} & 3.5\,\% & 12 & 97\,\% & 87\,\% & 90\,\%\\
8 + 8, two rows & 0.968 (0.952--0.973) & 0.969 & 0.6\,\% & 7 & 98\,\% & 100\,\% & 92\,\%\\\bottomrule
\end{tabularx}
\caption{Layouts with sensor error.
 Range: the five single networks; the main value is their averaged posterior. 
 False alarms, position error (median in cells, cavity sources) and detection rates are from the validation set.}
 \label{tab:layouts}
\end{table}

\begin{itemize}
\item \textbf{a~single probe already helps.} 
One probe in the middle of the cavity raises the balanced accuracy by $0.087$ [$0.063$, $0.109$] on the validation set 
and by $0.122$ [$0.069$, $0.177$] on the twins.
\item \textbf{The benefit of additional probes differs between datasets.} 
Four probes at mid-depth are not distinguishable from eight on the validation set ($-0.003$ [$-0.014$, $0.009$]) 
and slightly worse on the twins ($-0.027$ [$-0.051$, $-0.008$]). 
More probes still sharpen the position: 
the median error falls from 30 cells with one probe to 12 with eight.
\item \textbf{a~row sees sources near its own depth.} 
Eight probes at the mouth find all validation sources at $y\ge70$, but only 34\,\% at $y<50$. 
Eight at mid-depth find 95\,\% at $y<50$, but 66\,\% at $y\ge70$. 
The difficult position at $x=130$, $y=95$ is resolved by the row at the mouth: 20 of 20 twin sources instead of one.
\item \textbf{Two rows give a~higher point estimate.} 
With eight probes in total, two rows of four exceed one row of eight at mid-depth by $0.048$ [$0.013$, $0.081$] on the twins. 
On the validation set the difference is 0.0194 [$-0.0002$, $0.0405$], with a~lower limit just below zero. 
Against eight probes at the mouth the differences on validation and twins, 
respectively, are $0.066$ [$0.045$, $0.087$] and $0.096$ [$0.061$, $0.135$].
\item \textbf{Sixteen probes.}
Relative to $4+4$, the $8+8$ layout gains $0.026$ [$0.014$, $0.040$] on validation and $0.002$ [$-0.004$, $0.009$] on the twins. 
The lower row also moves from $y=40$ to $y=50$; 
Section~\ref{sec:density} separates the two changes.
\end{itemize}
Channel-source detection is largely insensitive to probe placement. 
For example, sources at $x\ge200$ are found in 99\,\% of the validation runs by every layout and those at $x<200$ in 77 to 82\,\%.

\subsection{Does direct sampling of the source explain the ranking?}\label{sec:overlap}
A~measurement within the source region can directly sample the imposed concentration profile. 
For each source we calculated the minimum Euclidean distance in grid cells from its actual center to any of the 4,900 window sampling points 
or any probe in either main eight-probe layout. 
We used the source coordinates without rounding and treated the window as a~discrete set of cell centers. 
All 469 validation sources have at least one non-integer coordinate. 
In this post hoc check we excluded a~run if this distance was at most its source radius $r$. 
The same runs were removed for all three observation designs. 
All source-free runs were retained and the decision rule was unchanged. 
The radius is a~geometric convention because the imposed profile has a~smooth boundary.

On validation this removes 54 of 469 sources: 36 touch the window, eight the mid-depth row and ten the two rows. 
On the twins it removes 72 of 448. 
Three channel positions at $x=380$ lie in the window (54 runs), 
and at $(270,50)$ the source center is five cells from the mid-depth probe at $(265,50)$ (18 runs). 
No twin source touches a~probe of the $4+4$ layout.

\begin{table}[H]\centering\small
\begin{tabularx}{\linewidth}{@{}Ycccc@{}}\toprule
 & \multicolumn{2}{c}{validation} & \multicolumn{2}{c}{twins}\\\cmidrule(lr){2-3}\cmidrule(l){4-5}
Balanced accuracy & all & restricted & all & restricted\\\midrule
sources & 469 & 415 & 448 & 376\\
window & 0.784 & 0.774 & 0.724 & 0.698\\
+ 8, mid-depth & 0.923 & 0.917 & 0.919 & 0.904\\
+ (4 + 4), two rows & 0.942 & 0.938 & 0.967 & 0.962\\\midrule
two rows minus mid-depth & 0.0194 & 0.021 & 0.048 & 0.057\\
\quad 95\,\% interval & [$-0.0002$, 0.0405] & [0.000, 0.043] & [0.013, 0.081] & [0.020, 0.094]\\\bottomrule
\end{tabularx}
\caption{All sources and the restricted set after excluding overlaps within the nominal source radius, with sensor error. 
The source-free runs are the same in both columns of each set.}
\label{tab:overlap}
\end{table}

The ranking persists on both restricted sets (Table~\ref{tab:overlap}). 
The paired change in the balanced accuracy difference ($4+4$ minus mid-depth, restricted minus full) is $+0.001$ [$-0.002$, $0.005$] on validation 
and $+0.009$ [0.004, 0.016] on the twins. 
We calculated these changes before rounding, using the same bootstrap draws for both sets of runs. 
On validation the interval for the layout difference still includes zero, with its lower limit at zero. 
At $y\ge70$ the two rows retain their advantage: 57 against 38 of 59 validation sources and 116 against 69 of 116 twin sources. 
The simulator applies the source update out to $r+2.5$ cells. 
We therefore also applied this cutoff to the minimum distances in \texttt{overlap\_runs.csv}, retaining all controls and repeating the paired bootstrap. This left 389 validation sources and 338 twin sources. 
The corresponding differences were $0.022$ [$0.000$, $0.044$] and $0.036$ [$0.001$, $0.069$]. 
The ranking thus persists even when no measurement point lies within the region where the simulator can directly impose the source profile. 
The restriction also changes the mixture of source positions, so the comparison does not measure the effect of removing a~probe.

\subsection{Detection thresholds, scores and sensor noise}
\label{sec:operating}
\begin{figure}[H]\centering
\includegraphics[width=.95\linewidth]{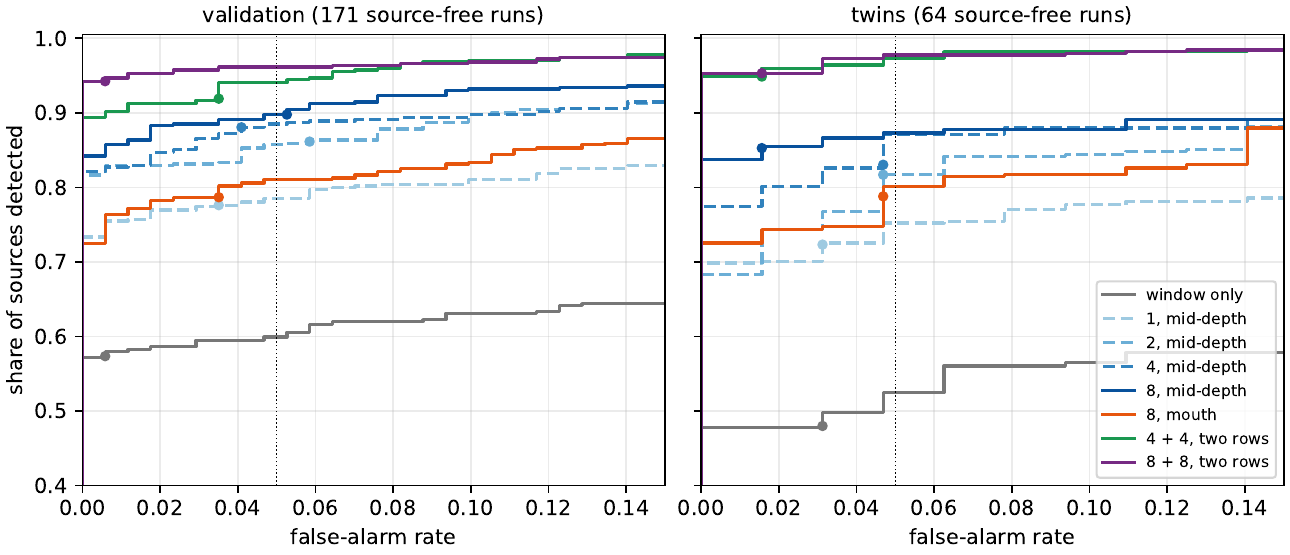}
\caption{Share of sources detected against the false-alarm rate, with sensor error. 
Dots mark the rule $p_{\rm src}>\pi_{\rm src}$, the dotted line a~false-alarm rate of 5\,\%.}
\label{fig:roc}
\end{figure}

The rule $p_{\rm src}>\pi_{\rm src}$ gives each layout a~different false-alarm rate. 
Figure~\ref{fig:roc} shows the whole trade-off, and Table~\ref{tab:operating} 
compares the two main layouts at a~false-alarm rate of at most 5\,\%. For this descriptive ROC comparison, we used labels from each evaluation set to select the lowest threshold satisfying the limit for each layout. 
We repeated selection within each bootstrap sample.

\begin{table}[H]\centering\small
\begin{tabularx}{\linewidth}{@{}Ycccc@{}}\toprule
 & 8, mid-depth & 4 + 4 & \multicolumn{2}{c}{difference}\\\midrule
\multicolumn{5}{@{}l}{\emph{validation}}\\
sources detected, false alarms $\le5\,\%$ & $89.8$\,\% & $94.0$\,\% & $4.3$ & [$0.7$, $7.6$]\\
area~under the ROC curve & $0.972$ & $0.989$ & $0.01$7 & [$0.009$, $0.027$]\\
Brier score & $0.059$ & $0.037$ & $-0.022$ & [$-0.034$, $-0.011$]\\
logarithmic score [bits] & $4.67$ & $4.52$ & $-0.15$ & [$-0.28$, $-0.02$]\\
position error, median [cells] & $8.1$ & $8.5$ & $0.4$ & [$-0.8$, $1.3$]\\
position error, 90th percentile [cells] & $34.7$ & $27.1$ & $-7.6$ & [$-12.0$, $-1.5$]\\\midrule
\multicolumn{5}{@{}l}{\emph{twins}}\\
sources detected, false alarms $\le5\,\%$ & $87.3$\,\% & $97.3$\,\% & $10.0$ & [$5.6$, $15.0$]\\
area~under the ROC curve & $0.954$ & $0.995$ & $0.041$ & [$0.021$, $0.069$]\\
Brier score & $0.082$ & $0.024$ & $-0.058$ & [$-0.091$, $-0.031$]\\
logarithmic score [bits] & $5.67$ & $5.06$ & $-0.61$ & [$-0.95$, $-0.31$]\\
position error, median [cells] & $7.9$ & $7.6$ & $-0.3$ & [$-1.5$, $0.6$]\\
position error, 90th percentile [cells] & $39.7$ & $22.3$ & $-17.4$ & [$-26.6$, $-6.6$]\\\bottomrule
\end{tabularx}
\caption{Two layouts with eight probes, with sensor error. 
Differences are $4+4$ minus mid-depth row; for the detected sources in percentage points. 
Position errors include all true sources, also undetected ones. 
The share of source-bearing runs is 73\,\% on validation and 87.5\,\% on the twins, 
so the scores are not comparable between the sets.}\label{tab:operating}
\end{table}

At the same limit on false alarms the advantage of $4+4$ is clearer than in balanced accuracy at the common threshold. 
The logarithmic score shows a~different pattern by depth. 
For sources at $50\le y<70$ the logarithmic score of $4+4$ is worse by about one bit on both sets. 
\paragraph{Transferring the thresholds.} 
To evaluate a~decision rule that can be applied without labels from the new runs, we fixed the thresholds on validation alone. 
The mid-depth row and the two rows each gave 8 false alarms in 171 validation controls, at thresholds of 0.7583 and 0.6114, respectively. 
On the twins, the same thresholds gave one false alarm each in 64 controls. The mid-depth row detected 382 of 448 sources (85.3\,\%) 
and the two rows detected 430 (96.0\,\%). 
The paired difference was 10.7 percentage points [6.0, 16.5]. 
These rates differ from the twin ROC operating points in Table~\ref{tab:operating}, 
which allow three false alarms in 64 controls.

\paragraph{Localisation.} 
The median errors are similar. 
The 90th percentile falls by 7.6 cells on validation and 17.4 cells on the twins with $4+4$. 
Across layouts on validation and the twins, 
the smallest circle centered on the estimate containing at least 90\,\% of the conditional mass covers 94 to 98\,\% of the true source centers, 
suggesting conservative coverage on these samples.

\paragraph{Repeated sensor noise.} 
The results above use one noise realization per run. 
We repeated the evaluation with 30 independent realizations and unchanged networks. 
The difference in balanced accuracy between $4+4$ and the mid-depth row was positive every time, 
with a~mean of 0.023 (range 0.002 to 0.038) on validation and 0.049 (0.037 to 0.068) on the twins. 
This shows that the ranking does not hinge on one noise sample. It adds no new flows.

\subsection{Which part of the record matters?}
\label{sec:timing}
We retrained the networks for the window 
and both main eight-probe layouts with only the first 20 snapshots ($K=0$--19) 
or only the last 20 ($K=40$--59). Both use the same number of readings. 
The excluded snapshots were set to zero in training and evaluation.

\begin{table}[H]\centering\small
\begin{tabularx}{\linewidth}{@{}Yccccccccc@{}}\toprule
 & \multicolumn{3}{c}{window} & \multicolumn{3}{c}{+ 8, mid-depth} & \multicolumn{3}{c}{+ (4 + 4)}\\\cmidrule(lr){2-4}\cmidrule(lr){5-7}\cmidrule(l){8-10}
Snapshots & all & first & last & all & first & last & all & first & last\\\midrule
bal.\ accuracy, validation & 0.782 & 0.785 & 0.617 & 0.924 & 0.911 & 0.746 & 0.947 & 0.946 & 0.760\\
bal.\ accuracy, twins & 0.728 & 0.740 & 0.629 & 0.914 & 0.881 & 0.787 & 0.969 & 0.956 & 0.853\\
false alarms, validation [\%] & 0.6 & 1.2 & 16 & 4.7 & 3.5 & 6.4 & 2.9 & 0.6 & 9.4\\
detected $y<50$, validation [\%] & 1 & 2 & 14 & 95 & 84 & 85 & 90 & 78 & 78\\
detected $y<50$, twins [\%] & 3 & 0 & 14 & 97 & 66 & 78 & 97 & 79 & 71\\\bottomrule
\end{tabularx}
\caption{All 60 snapshots, the first 20 and the last 20, with sensor error. 
Newly trained networks; those with all snapshots reproduce the balanced accuracy of the original networks within 0.006.}
\label{tab:timing}
\end{table}

The early record gives higher balanced accuracy than the late record. 
In particular, the difference in balanced accuracy is 0.17 to 0.19 on validation and 0.09 to 0.11 on the twins, 
and all six intervals exclude zero. 
In five of the six comparisons, using only the first 20 snapshots reduced balanced accuracy by at most 0.013 or slightly increased it. 
For the mid-depth row on the twins the loss was 0.033 [0.013, 0.056]. 
Deep sources are the exception. 
For $y<50$, restricting the input to the first 20 snapshots 
reduces validation sensitivity by 11.0 percentage points [4.3, 18.3] for the mid-depth row 
and 12.1 [4.7, 20.2] for two rows. 
On the twins the corresponding losses are 31.0 [15.4, 50.0] and 17.2 [5.8, 31.5]. 
The full record adds both the middle and final thirds, so this comparison cannot isolate their individual contributions.

\subsection{Probe density and depth of the lower row}
\label{sec:density}
Two further layouts, $4+4$ at $y=90$ and $50$ 
and $8+8$ at $y=90$ and $40$, 
complete a~$2\times2$ design (Table~\ref{tab:density}).

\begin{table}[H]\centering\small
\begin{tabularx}{\linewidth}{@{}Ycccc@{}}\toprule
 & \multicolumn{2}{c}{lower row at $y=40$} & \multicolumn{2}{c}{lower row at $y=50$}\\\cmidrule(lr){2-3}\cmidrule(l){4-5}
 & 4 + 4 & 8 + 8 & 4 + 4 & 8 + 8\\\midrule
balanced accuracy, validation & 0.947 & 0.966 & 0.953 & 0.970\\
balanced accuracy, twins & 0.969 & 0.971 & 0.961 & 0.975\\
detected at $y<50$, validation / twins & 90 / 97\,\% & 96 / 98\,\% & 90 / 84\,\% & 92 / 93\,\%\\
median position error in the cavity, validation / twins & 11 / 10 & 7 / 9 & 11 / 8 & 7 / 8\\\bottomrule
\end{tabularx}
\caption{Density of the rows and depth of the lower row, with sensor error. 
The upper row is at $y=90$. 
Newly trained networks; position errors in cells.}
\label{tab:density}
\end{table}

\begin{itemize}
\item \textbf{Denser rows help a~little.} 
Doubling the probes raises the balanced accuracy on validation by $0.019$ [$0.006$, $0.036$] 
with the lower row at $y=40$ 
and by $0.017$ [$0.003$, $0.034$] at $y=50$. 
On the twins the gains are $0.002$ [$-0.003$, $0.009$] and $0.015$ [$0.002$, $0.035$]. 
The median position error in the cavity falls by about four cells on validation; 
on the twins it does not change measurably.
\item \textbf{The depth of the lower row matters less.} 
Moving it from $y=40$ to 50 changes the balanced accuracy by at most $0.008$,
 and all four intervals include zero. 
 On the twins, however, the $4+4$ layout with the lower row at $y=50$ finds 12 percentage points fewer sources at $y<50$ [$2$, $24$].
\end{itemize}
The denser rows also use other streamwise positions, so this compares two particular grids and not the number of probes in general.

\subsection{Simple detectors with the same measurements}
\label{sec:simple}
Is a~large network needed to use these measurements, and does the ranking of the layouts depend on it? 
In a~post hoc comparison we reduced each record to a~fixed set of features 
and trained two standard classifiers to decide only whether a~source is present.

\paragraph{Features and training.} 
We divide the window into two streamwise and seven vertical parts 
and follow the spatial mean and the 95th percentile of $C'$ in each. 
With one series per probe this gives 28 time series for the window alone and 36 with eight probes. 
Each series is described by ten numbers: 
the mean and the maximum in each third of the record, 
the first index of a~pair of consecutive values above 0.03 (60 if no pair exists), 
whether this happens at all, 
the mean positive excess above 0.03 over the first 20 snapshots 
(zero contribution below the threshold) 
and the fraction of snapshots above 0.03. 
The bulk velocity and both inlet profiles contribute 197 features, 
giving 477 with the window alone and 557 with probes. 
For logistic regression we discarded four constant threshold-crossing indicators 
and standardized the remaining 473 or 553 features using the training data. 
The boosted trees used all 477 or 557 features.

We use logistic regression with an $L_2$ penalty and gradient-boosted trees, 
with settings fixed in advance and no tuning (Appendix~\ref{app:network}). 
Both are trained on the 5,052 training runs with one noise realisation each. 
For each layout we reconstructed the original noisy inputs on validation and the twins. 
The frozen networks reproduced the stored probability of no source for all 3,456 run--layout pairs. 
Thus all three methods use identical measurements within a~layout. 
The window noise is shared across layouts, whereas the two probe arrays have separate noise draws. 
A~third model, a~logistic regression on the inlet data~alone, 
tests whether the inlet conditions reveal the presence of a~source.

\begin{table}[H]\centering\small
\begin{tabularx}{\linewidth}{@{}Yccc@{}}\toprule
Area~under the ROC curve & window & + 8, mid-depth & + (4 + 4), two rows\\\midrule
\multicolumn{4}{@{}l}{\emph{validation}}\\
network & 0.793 [0.760, 0.825] & 0.972 [0.960, 0.982] & 0.989 [0.982, 0.995]\\
boosted trees & 0.771 [0.732, 0.808] & 0.954 [0.929, 0.974] & 0.972 [0.948, 0.988]\\
logistic regression & 0.760 [0.719, 0.801] & 0.921 [0.892, 0.946] & 0.929 [0.902, 0.954]\\\midrule
\multicolumn{4}{@{}l}{\emph{twins}}\\
network & 0.757 [0.686, 0.830] & 0.954 [0.925, 0.975] & 0.995 [0.988, 0.999]\\
boosted trees & 0.771 [0.701, 0.836] & 0.940 [0.912, 0.966] & 0.980 [0.962, 0.994]\\
logistic regression & 0.732 [0.675, 0.792] & 0.875 [0.841, 0.911] & 0.922 [0.880, 0.962]\\\bottomrule
\end{tabularx}
\caption{Detection by the networks and by two simple classifiers from the same measurements, with sensor error. 
Network AUC is computed from the source probability after averaging the five posterior vectors. 
Differences in the text are paired estimates calculated before rounding.}
\label{tab:simple}
\end{table}

\begin{itemize}
\item \textbf{With probes the networks have the highest area~under the curve.} 
For the primary comparison within this exploratory analysis, the $4+4$ layout on the twins, 
the area~under the curve is $0.073$ [$0.035$, $0.110$] higher for the network than for logistic regression. 
After excluding overlaps within the nominal radius as in Section~\ref{sec:overlap}, 
the difference remains $0.072$ [$0.032$, $0.114$]. 
Boosted trees come closer: 
the difference is $0.015$ [$0.004$, $0.029$] on the twins 
and $0.017$ [$0.003$, $0.038$] on validation. 
For the mid-depth row on the twins it is $0.013$ and its interval includes zero [$-0.004$, $0.032$].
\item \textbf{Two rows also help the simple detectors on the twins.} 
There the gain over the mid-depth row is $0.047$ [$0.011$, $0.084$] for logistic regression 
and $0.040$ [$0.020$, $0.065$] for boosted trees, 
against $0.041$ [$0.021$, $0.069$] for the network. 
On validation it is $0.018$ [$0.008$, $0.028$] for the trees, 
but only $0.009$ [$-0.005$, $0.024$] for logistic regression.
The difference between the layout gains of the network and logistic regression 
is $-0.006$ [$-0.042$, $0.030$] on the twins and $0.008$ [$-0.005$, $0.022$] on validation. 
After removing direct overlaps on the twins, 
the AUC gains for two rows are $0.063$ [$0.025$, $0.102$] for logistic regression, 
$0.0475$ [$0.0236$, $0.0759$] for boosted trees 
and $0.049$ [$0.025$, $0.082$] for the network.
\item \textbf{With the window alone the AUC differences are uncertain.} 
All four intervals between the network and a~simple detector include zero. 
This does not establish equivalence. 
At the common threshold the network has the higher balanced accuracy on validation, 
by $0.063$ [$0.022$, $0.107$] against logistic regression 
and by $0.040$ [$0.016$, $0.070$] against the trees.
\item \textbf{Inlet-only logistic regression performs near chance.} 
On validation its area under the curve is $0.493$ [$0.439$, $0.548$]. 
On the twins it is $0.5$ by construction, 
because each flow contributes one control and seven source-bearing runs with identical inlet data. 
The two classes thus have the same distribution of inlet-only scores.
\end{itemize}

We selected a~threshold separately for each classifier on validation, 
allowing at most eight false alarms in 171 controls. 
With these thresholds held fixed for the $4+4$ layout on the twins, 
the network detected 430 of 448 sources (96.0\,\%), 
boosted trees detected 414 (92.4\,\%) 
and logistic regression detected 319 (71.2\,\%). 
The corresponding false-alarm counts were 1, 3 and 3 out of 64 controls. 
The sensitivities therefore describe transferred thresholds with different achieved false-alarm rates.

The comparison includes the choice of features and the training procedure as well as the type of model. 
The networks are trained with new noise and mixtures of source-free runs, and they estimate the source position, which the simple detectors do not.

\subsection{Test on new hidden runs}
\label{sec:hidden}
We used validation flows for checkpoint selection, and the twins share inlets with training flows.
For an independent test (\texttt{eval\_layout}), we generated 72 further flows 
from the same Sobol sequence with new inlets, sources and turbulence, subject to the same restriction $U_b<0.055$ (lattice units) 
as in \texttt{eval\_source}. 
One flow failed the quality check for unsteadiness.
Before obtaining predictions, we specified the selection rule and comparisons in writing. 
We took the first 64 accepted flows in order of group identifier 
and then excluded runs with the sinusoidal scalar inlet family withheld from training.
This left 444 runs (119 source-free, 191 with a~channel source and 134 with a~cavity source).
We evaluated the unchanged networks once and used the same detection threshold for all three configurations ($3810/5052\simeq0.754$).

\begin{table}[H]\centering\small
\begin{tabularx}{\linewidth}{@{}Yccc@{}}\toprule
Preplanned test, 444 runs, with sensor error & window & + 8, mid-depth & + (4 + 4), two rows\\\midrule
balanced accuracy & 0.774 & 0.913 & 0.936\\
\quad 95\,\% interval & [0.736, 0.809] & [0.868, 0.950] & [0.895, 0.966]\\
\quad range of the five networks & 0.765--0.773 & 0.879--0.914 & 0.923--0.943\\
area~under the ROC curve & 0.777 & 0.956 & 0.980\\
gain $G$ [bits per run] & 3.29 & 4.69 & 4.84\\
false alarms (119 runs) & 5.9\,\% & 7.6\,\% & 6.7\,\%\\
median position error, channel / cavity [cells] & 5.9 / 52 & 5.5 / 11 & 5.7 / 11\\\midrule
detected: channel, $x<200$ (57) & 88\,\% & 88\,\% & 89\,\%\\
detected: channel, $x\ge200$ (134) & 100\,\% & 99\,\% & 99\,\%\\
detected: cavity, $y\ge70$ (53) & 15\,\% & 66\,\% & 94\,\%\\
detected: cavity, $50\le y<70$ (30) & 3\,\% & 90\,\% & 83\,\%\\
detected: cavity, $y<50$ (51) & 8\,\% & 94\,\% & 90\,\%\\\bottomrule
\end{tabularx}
\caption{The single evaluation on \texttt{eval\_layout}. 
In parentheses the number of runs. 
The gain uses the same reference distribution $q$ as for validation and the twins.}
\label{tab:hidden}
\end{table}

\begin{itemize}
\item \textbf{The primary comparison is inconclusive.} 
At the common threshold, two rows of four detected 305 of 325 sources and produced 8 false alarms in 119 source-free runs. 
The mid-depth row of eight detected 293 sources and produced 9 false alarms. 
The paired difference in balanced accuracy (two rows minus one) was $+0.023$ [$-0.002$, 0.051]. 
The estimate is close to the validation difference (0.019), but the interval includes zero.
\item \textbf{The prespecified secondary comparison supports adding probes.} 
The mid-depth row increased balanced accuracy over the window alone by 0.139 [0.114, 0.165].
\item \textbf{Descriptive comparisons of the two layouts.} 
The paired difference in ROC AUC was $+0.023$ [0.008, 0.042], 
calculated before rounding the values in Table~\ref{tab:hidden}. 
AUC measures how well the scores rank source-bearing runs above source-free runs across thresholds. 
Its positive interval does not establish an advantage in balanced accuracy at the fixed threshold. 
The difference in gain $G$ was $+0.15$ [0.02, 0.30] bits per run.
\item \textbf{Detection by depth (descriptive).} 
At $y\ge70$, two rows detected 50 of 53 sources versus 35 for the mid-depth row, 
a~difference of 28 percentage points [14, 43].
The corresponding counts were 25 versus 27 of 30 at $50\le y<70$ ($-7$ points [$-19$, 4]) 
and 46 versus 48 of 51 at $y<50$ ($-4$ points [$-10$, 0]).
\item \textbf{False alarms clustered within a~flow.} 
The window alone produced 7 false alarms in 119 controls, compared with 1 in 171 on validation. 
Both probe layouts misclassified all four controls from the flow with the lowest bulk velocity. 
This single flow accounted for four of nine false alarms for the mid-depth row and four of eight for two rows. 
We identified this pattern after evaluation and made no changes to the models or thresholds.
\end{itemize}

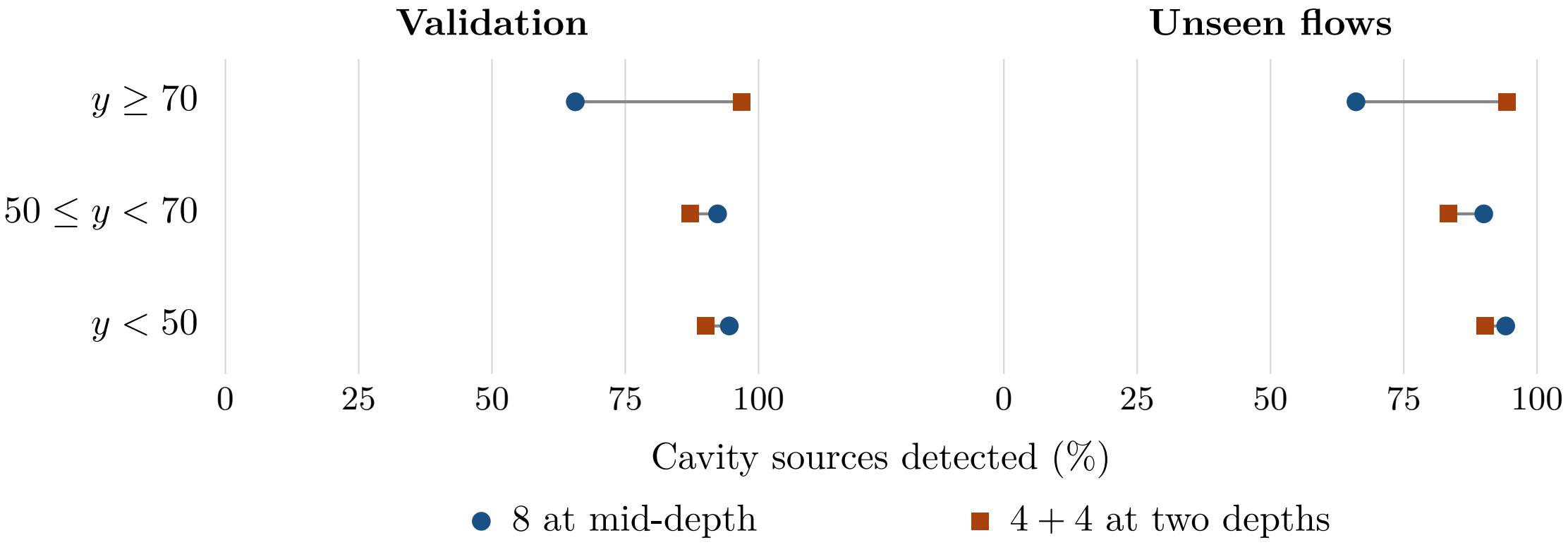
\begin{figure}[htbp]\centering
\begin{tikzpicture}[x=1cm,y=1cm,font=\small]
\definecolor{midrow}{RGB}{25,81,132}
\definecolor{bothrows}{RGB}{168,65,11}
\foreach \offset/\name in {0/Validation,7.3/Unseen flows}{
\begin{scope}[shift={(\offset,0)}]
\node[font=\small\bfseries] at (2.5,3.55){\name};
\foreach \x/\pct in {0/0,1.25/25,2.5/50,3.75/75,5/100}{
\draw[black!16] (\x,.25)--(\x,3.2);
\node[below,font=\footnotesize] at (\x,.25){\pct};}
\end{scope}}
\foreach \y/\band/\a/\b/\c/\d in {2.8/{y\ge70}/65.625/96.875/66.038/94.340,1.75/{50\le y<70}/92.308/87.179/90/83.333,.7/{y<50}/94.505/90.110/94.118/90.196}{
\node[left] at (-.12,\y){$\band$};
\foreach \xx/\u/\v in {0/\a/\b,7.3/\c/\d}{
\begin{scope}[shift={(\xx,\y)}]
\draw[black!48,thick] ({\u/20},0)--({\v/20},0);
\fill[midrow] ({\u/20},0) circle (2.5pt);
\fill[bothrows] ({\v/20-.08},-.08) rectangle ({\v/20+.08},.08);
\end{scope}}}
\node at (6.15,-.55){Cavity sources detected (\%)};
\fill[midrow] (2.4,-1.13) circle (2.5pt);
\node[right] at (2.55,-1.13){8 at mid-depth};
\fill[bothrows] (7,-1.21) rectangle (7.16,-1.05);
\node[right] at (7.22,-1.13){$4+4$ at two depths};
\end{tikzpicture}
\caption{Sensitivity by source depth at the common decision rule, with sensor error. Lines connect the two estimates within each depth band. From top to bottom the numbers of sources are 64, 39 and 91 on validation and 53, 30 and 51 on the new hidden set. These are point estimates.}\label{fig:depth}
\end{figure}

\section{Discussion}
\paragraph{What a~row can miss.} 
Moving eight probes from mid-depth to the mouth raises validation sensitivity for shallow sources ($y\ge70$) from 66 to 100\,\% 
but reduces it for deep sources ($y<50$) from 95 to 34\,\%. 
One possible explanation is that probes near the source depth 
intercept a~plume before dilution and the arrival of scalar from the inlet obscure its signature. 
The spatial pattern in Fig.~\ref{fig:layouts} supports this interpretation. 
So does the timing: 
the first third of the record gives much better detection than the last (Section~\ref{sec:timing}). 
Yet the networks find more deep sources when they also see the later snapshots, 
so early arrival is not the only usable evidence. 
These comparisons do not trace the plume trajectory.

\paragraph{Choosing a~layout.} 
Among the three original eight-probe designs, $4+4$ gives the highest overall balanced accuracy on validation and twins, 
and it again exceeds the mid-depth row on the hidden runs. 
The comparison fixes the probe budget. 
Splitting the row changes both the heights and the streamwise coordinates, 
so the effect of vertical coverage alone cannot be inferred. 
Validation sensitivity falls by about four to five percentage points in the two lower bands (Fig.~\ref{fig:depth}). 
The hidden runs show the same exchange: 
94 instead of 66\,\% of the sources at $y\ge70$, 
but 83 instead of 90\,\% and 90 instead of 94\,\% in the two lower bands. 
Balanced accuracy gives equal weight to source-bearing and source-free runs, 
but each depth band contributes to sensitivity in proportion to its source count. 
The preferred layout therefore depends on the distribution of source locations and the cost of missing a~source at each depth. 
On validation, for cavity sources the two layouts have the same median position error of 12 cells, 
even though their detection rates differ. 
Across all source positions, the 90th percentile of the error falls by about 44\,\% on the twins (Table~\ref{tab:operating}). 
The reduction in validation logarithmic score and the increase in gain on the hidden set both favour two rows by approximately 0.15 bits per run.

\paragraph{Role of the network.} 
On the twins, changing from one row to two increases AUC by 0.041 for the network, 
0.040 for boosted trees and 0.047 for logistic regression (Section~\ref{sec:simple}). 
All three classifiers retain this ordering after the overlap exclusion on the twins. 
On validation the estimated gain for logistic regression is smaller and its interval includes zero. 
These results suggest that the choice of sampling points matters across different classifiers.

The choice of classifier still matters for a~given layout. 
With two rows, the network exceeds boosted trees by 0.015 in AUC on the twins. 
This modest difference in overall discrimination need not imply similar sensitivity at a~particular operating point. 
Only the network was evaluated for localization. 
The comparison cannot isolate the effect of architecture 
because the models also differ in their input representation, augmentation and training objectives.

\paragraph{Operating point.} 
The common decision rule gives different false-alarm rates. 
On validation, the window alone produces about one false alarm in 171 source-free runs and the mid-depth row of eight about nine. 
The $4+4$ layout produces about six. 
On the hidden set the three rates are closer, with 7, 9 and 8 false alarms in 119 source-free runs. 
Four of the nine and four of the eight false alarms for the probe layouts came from the same slow flow. 
Runs sharing a~flow can therefore contribute several errors together. 
This observation motivates reporting flow-level uncertainty. 
A~single such cluster cannot establish a~dependence on bulk velocity.

When we select thresholds separately on each set to limit false alarms to 5\,\%,
the sensitivity of $4+4$ exceeds that of the mid-depth row by 4.3 percentage points on validation and 10.0 on the twins. 
Transferring the validation thresholds to the twins gives a~difference of 10.7 points. 
We did not select or transfer thresholds on the hidden set, which was reserved for the comparison fixed in advance. 
The twins include only 64 source-free runs, so a~single additional false alarm changes the estimated rate by about 1.6 percentage points. 
One observed false alarm in the transfer experiment cannot guarantee a~rate below 5\,\% on future flows.

\paragraph{Limits.}
\begin{itemize}
\item The comparison of all seven layouts rests on the validation set, 
which also chose the training step, and on twins that share their inlets with the training data. 
Only the window and two layouts were tested on new hidden runs, and the resulting interval for the layout difference includes zero.
\item The new test uses the same simulator and geometry and is restricted to $U_b<0.055$ in lattice units. 
It tests transfer to unseen flows within that range. 
Transfer to other solvers, geometries or laboratory measurements remains untested.
\item The restriction in Section~\ref{sec:overlap} 
and the analyses in Sections~\ref{sec:operating} to~\ref{sec:simple} 
were specified after the layouts had been compared and are evaluated on the same two sets. 
They are exploratory and do not replace a~test on unseen flows. 
The networks for Table~\ref{tab:precision} and Sections~\ref{sec:timing} and~\ref{sec:density} were newly trained.
\item All results assume that the channel and the cavity are clean when the observation starts. 
An existing background could mask early arrivals. A
cavity that already contains the scalar is a~different problem.
\item The sensor error has no drift and no delay, and the probes do not disturb the flow.
\item The data~describe one geometry on one plane. At $Sc=0.08$ the molecular diffusivity is $12.5\nu$. 
Performance for less diffusive tracers remains uncertain.
\item Every layout includes the outlet window. 
Probes without the window were not studied here.
\end{itemize}

\section{Conclusions}
The outlet window provides little evidence usable by our networks for deep cavity sources. 
The paired simulations show why this finding cannot be generalised to every observer or sensor error model. 
For sources near the cavity mouth, the benefit of adding a~logarithmic input persisted in full precision.

Adding a~single central probe increases validation balanced accuracy from 0.784 to 0.871. 
At a~fixed budget of eight probes, moving all probes towards the mouth improves shallow-source detection at a~substantial cost in deep-source sensitivity. 
Splitting the probes between two depths gives the best overall result among the three original eight-probe designs on validation and the twins. 
Its advantage over the mid-depth row is clearer on the twins than on validation, where the interval just includes zero.
With thresholds selected separately for each layout on validation and transferred to the twins, 
two rows detect 96\,\% of sources compared with 85\,\% for the mid-depth row at the same observed false-alarm rate.

On validation and the twins, 
the three main designs retain their ordering in balanced accuracy after excluding overlaps within the full source update region. 
On the twins, both simple classifiers also achieve higher AUC with two rows than with one. 
The networks separate source-bearing from source-free runs better than logistic regression when probes are present, 
whereas their advantage over boosted trees is small.

The first third of the record gives higher balanced accuracy
than the final third for all three observation designs tested. 
For deep sources, however, restricting the probes and window to the first third reduces sensitivity relative to the full record.

A~preplanned test on unseen flows confirms the benefit of the probes: 
eight at mid-depth raise balanced accuracy from 0.774 to 0.913. 
The two-row layout reaches 0.936, but its advantage of 0.023 [$-0.002$, $0.051$] remains inconclusive. 
For sources at $y\ge70$, the descriptive comparison shows that two rows detect 50 of 53 sources (94\,\%) against 35 (66\,\%) for the mid-depth row. 
A~larger independent test could narrow the interval for the overall difference. 
The choice of layout also depends on which depths matter most for detection.

\appendix
\section{Network inputs and training protocol}
\label{app:network}
\begin{tabularx}{\linewidth}{@{}lY@{}}\toprule
Component & Specification for the controlled experiments\\\midrule
Spatial input & $122\times98\times50$: two channels per snapshot and two inlet profiles repeated along the streamwise direction. 
Divide the velocity profile by $U_b$. 
The linear-only precision control sets the second feature to zero.\\
Encoder & Four stages with 64, 128, 256 and 256 output channels. 
Each applies two $3\times3$ convolutions with one-cell padding, each followed by group normalization (eight groups) and SiLU. 
The first convolution of stages 2--4 uses stride 2. All others use stride 1.\\
Dense input & Concatenate $(U_b-0.04)/0.012$ and two features per probe per snapshot to form $g\in\mathbb R^{1+120n}$. 
Add a~learned affine projection of $g$ to all spatial positions of the $256\times13\times7$ encoder output.\\
Fusion & Flatten the result and apply two fully connected layers of width 1024, each followed by SiLU, with dropout (0.2) after the first activation. For $n>0$, separately project $g$ to 1024 units, apply SiLU and add the result to the second layer's output.\\
Output heads & Two linear maps give 3751 classification logits and two parameters for the radius. 
Only the classification logits enter detection and localization.\\
Augmentation & For an eligible source-free run, with probability 0.5 mix it with another source-free run from the same flow using a~uniform mixing weight in $[0,1]$. Mix the inlet concentration profiles consistently.\\
Optimisation & At update $j=1,\ldots,6000$, the learning rate is $3\times10^{-4}\min(1,j/300)[1+\cos(\pi(j-1)/6000)]/2$.\\
Weight averaging & After update $j$, the decay of the exponential moving average is $\min(0.998,(1+j)/(10+j))$. Select a~checkpoint for each seed separately.\\
Ensemble & Average the five probability vectors before thresholding or estimating position.\\\bottomrule
\end{tabularx}

\paragraph{Training targets and loss.} For a~source centered at $z$, let $b_j$ denote the center of block $j$. The target has $T_0=0$ and
\[
 T_j=\frac{\exp(-\|b_j-z\|^2/(2s^2))}
 {\sum_{k=1}^{3750}\exp(-\|b_k-z\|^2/(2s^2))},\qquad s=4\ \text{cells}.
\]
For a~source-free run, $T_0=1$ and all other entries vanish. The radius head predicts a~mean $\mu$ and a~log variance $\ell$ clipped to $[-6,3]$ for the scaled radius $u=(r-5.5)/2.5$. With $B$ the batch and $B_+$ its source-bearing subset, the loss is
\[
 \mathcal L=-\frac{1}{|B|}\sum_{i\in B}\sum_{j=0}^{3750}T_{ij}\log p_{ij}
 +\frac{0.1}{2\max(1,|B_+|)}\sum_{i\in B_+}
 \left[\ell_i+(u_i-\mu_i)^2\exp(-\ell_i)\right].
\]
Here $p_{ij}$ is the individual network's softmax probability and the logarithm is natural. 
Checkpoint selection uses the unsmoothed hypothesis labels. The physical radius $r$ is distinct from the radius of the 90\,\% localization region.

\paragraph{Simple classifiers.} 
We used scikit-learn. 
Logistic regression used an $L_2$ penalty with inverse regularization strength $C=1$, L-BFGS, a~tolerance of $10^{-8}$ and a~limit of 5,000 iterations. 
Histogram-based gradient boosting used logistic loss, 150 iterations, 
a~learning rate of 0.05, at most 15 leaves per tree, 
at least 30 samples per leaf and $L_2$ regularization of 1. 
We disabled early stopping and used random seed 20261230.

\section*{Data~and reproducibility}
\begin{sloppypar}
The training, validation and twin simulations are available in the published dataset~\cite{dataset}. 
The network and loss are defined in \texttt{post\_net.py}. 
The analysis uses 
\texttt{post\_net\_log.py} (window),
\texttt{ideal\_observer.py} and \texttt{d8\_observers.py} (bounds), 
\texttt{post\_probe\_log.py} (eight probes), 
\texttt{post\_probe\_layout.py} (layouts), 
\texttt{D1\_D3.py} (operating points, scores, position), 
\texttt{d4\_noise.py} (sensor noise), 
\texttt{d567\_train.py} (precision, timing, density), 
\texttt{D4\_D7.py} (paired analyses), 
\texttt{prekryv.py} (sources touching a~sampling point), 
\texttt{d9\_features.py}, \texttt{d9\_fit.py} and \texttt{d9\_eval.py} (simple detectors), 
\texttt{spolecne.py} (shared metrics) and 
\texttt{post\_eval\_layout.py} (new hidden set). 
For \texttt{eval\_layout}, the written plan (\texttt{PLAN.md}) and run manifest (\texttt{manifest.csv}) document the selection. 
The script \texttt{tabulky.py} computes the metrics and paired differences from the stored predictions (\texttt{layout\_hidden.npz}) 
without rerunning the networks. 
For the additional $r+2.5$ check, we retained sources for which the minimum of the three distances 
(\texttt{d\_W}, \texttt{d\_CKn}, \texttt{d\_LR44}) exceeded $r+2.5$ and used the same resampling scheme as for the nominal radius. 
The scripts and the new hidden set are not part of the dataset. 
The simulation archive alone therefore does not suffice to reproduce the independent test. 
Appendix~\ref{app:network} summarises the controlled retraining protocol.
\end{sloppypar}

\paragraph{Acknowledgements.} The computations were performed on the HOP/TEN computing
infrastructure at the Faculty of Mechanical Engineering,
Czech Technical University in Prague, supported by the project
\emph{Development of infrastructure facilities for PhD
programmes at CTU} (Reg.~No.~CZ.02.01.01/00/22\_012/0006347)
under the Johannes Amos Comenius Programme.

The flow calculations used PeriodicShiftLBM by Štěpán Müller~\cite{psl_code}.
We thank Adam Bednář for an independent model and for discussions of source detection.

\section*{Declaration of generative AI in scientific writing}
The author used OpenAI's GPT-6.3 Astra~and Anthropic's Claude Opus 5.6 to help organize the article, 
draft and edit the English text, check numerical results and their interpretation, 
and prepare tables and figures from those results.
The author takes responsibility for the scientific interpretation and the final text.

\end{document}